\documentclass[aps,prl,reprint,superscriptaddress,nofootinbib,floatfix]{revtex4-2}
\usepackage{graphicx}
\usepackage{amsmath,amssymb,bm}
\usepackage[hidelinks]{hyperref}
\newcommand{\kket}[1]{|#1\rangle\!\rangle}
\newcommand{\bbra}[1]{\langle\!\langle #1|}
\newcommand{\Ztot}{Z_{\mathrm{tot}}}

\begin{document}
\title{Classical simulation of long-time quench dynamics in two dimensions}
\author{Runze Chi}
\thanks{These authors contributed equally to this work.}
\author{Xiao-Yu Ouyang}
\thanks{These authors contributed equally to this work.}
\affiliation{Division of Chemistry and Chemical Engineering,
California Institute of Technology, Pasadena, California 91125, USA}
\author{Yilun Yang}
\affiliation{Department of Mathematics, University of California,
Berkeley, California 94720, USA}
\author{Lin Lin}
\affiliation{Division of Engineering and Applied Science, California Institute of Technology, Pasadena, CA 91125, USA}
\affiliation{Department of Mathematics, University of California, Berkeley, California 94720, USA}
\affiliation{Applied Mathematics and Computational Research Division, Lawrence Berkeley National Laboratory, Berkeley, CA 94720, USA}
\author{Garnet Kin-Lic Chan}
\email{gkc1000@gmail.com}
\affiliation{Division of Chemistry and Chemical Engineering,
California Institute of Technology, Pasadena, California 91125, USA}
\begin{abstract}
Entanglement growth makes it difficult to classically simulate long-time
quantum dynamics after a quench. To improve such simulations, we introduce alternating
state--operator compression (ASOC), in which the state and
observable alternately guide the choice of subspace retained
in each other's compression. We demonstrate the power of this simple scheme
in classical simulations of two-dimensional spin quench dynamics in three models: a benchmark critical field Ising quench with 121 spins, a 97-qubit 2D $XY$ non-equilibrium magnon relaxation  recently studied on Google's Willow processor, and a 56-qubit digitized Ising magnetism experiment recently studied on Quantinuum's H2 processor. For the critical field quench, we extend the time-scale of reliable observable dynamics by a factor of $\approx 5$ compared to prior state-of-the-art.
For Google's $XY$ experiment, we converge the dynamics of the lowest-frequency magnon mode over a full oscillation period, a regime previously estimated to be infeasible for tensor networks.
For Quantinuum's 56-qubit Ising experiment, we converge classical predictions for the squared magnetization beyond the timescale of the experiment.
\end{abstract}
\maketitle
\raggedbottom

\textit{Introduction.}---Describing the nonequilibrium quantum dynamics of isolated
quantum many-body systems is a central challenge in classical simulation. For a generic
thermalizing system, the entanglement entropy of the evolving
state grows linearly in time after a global quench~\cite{calabrese2005,kim2013ballistic},
so an exact tensor-network representation of the full state
quickly becomes intractable. In many physics applications, however, one is interested only in the dynamics of a few local observables. This
raises the possibility of using less expensive classical algorithms to obtain their dynamics.

Several approaches have been devised to target local observable dynamics. Some
prioritize retaining local information during approximate state evolution~\cite{white2018dmt,guharoy2024rtebd,artiaco2024lite,wille2026locally,rudolph2026markov,zhou2026tnbt},
while others evolve the observable in the Heisenberg
picture~\cite{rakovszky2022,begusic2024spd,perez2026state,bhandari2026readout,anand2026hydrodynamics}.
Hybrid methods
combine the two approaches by independently evolving the state
forward and the observable backward to an intermediate time,
where their overlap gives the expectation value~\cite{begusic2024sciadv,rudolph2026pauli,xu2026healed,hu2026hybrid}.
The above all compute an approximate evolution along the time-direction. Alternative strategies contract the space-time tensor network generated by the evolution along a spatial direction ~\cite{banuls2009folding,lerose2021influence,frias2022lightcone,carignano2024rtm,grassi2026rtm,carignano2026sweeps, ouyang2026hubbard}, or along an arbitrary tree~\cite{manabe2026ctbmps}.

Here, we introduce a simple and effective approximation for local observable dynamics that we term \emph{alternating state--operator compression} (ASOC).
Unlike in the hybrid methods described above, the basic idea is for the state and observable to guide
each other's compression in forward and backward sweeps. A conceptually related scheme has been explored in
Ref.~\cite{kim2026dynamical},
but here we use a different truncation that targets the overlap of the time-evolved state and observable.
We apply ASOC to a quench on a 121-site Ising lattice, magnon
dynamics in a 97-qubit $XY$ model studied with Google's Willow processor~\cite{andersen2026magnon}, and a
56-qubit Ising experiment on Quantinuum's H2
processor~\cite{haghshenas2026,mandra2026mps}. With single GPU computation, we reach time-scales that surpass those from all prior classical results, allowing us to observe regimes where current quantum experiments are no longer reliable.

\begin{figure}[!t]
\centering
\includegraphics[width=\columnwidth]{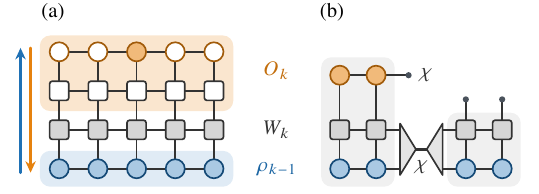}
\caption{Alternating state--operator compression.
(a) Forward (blue) and backward (orange) sweeps through layer $W_k$.
(b) The observable $O_k$ (orange) guides the compression of
$W_k\rho_{k-1}$, with the two triangles representing the projector
on a spatial bond.}
\label{fig:schematic}
\end{figure}

\textit{Method.}---For an initial density matrix $\rho_0$ and a
circuit of $K$ unitary layers $U_k$, the expectation value of
an observable $O$ at time $T$ is
\begin{equation}
 \langle O\rangle(T)=\bbra{O}W_K\cdots W_1\kket{\rho_0},
 \label{eq:value}
\end{equation}
where $W_k\kket{A}=\kket{U_k A U_k^\dagger}$ and
$\bbra{A}B\rangle\!\rangle=\mathrm{Tr}(A^\dagger B)$.
At the cut after layer $k$, $\rho_k$ approximates
$\rho_0$ evolved forward through the first $k$ layers, and $O_k$
approximates $O$ evolved backward through the remaining $K-k$ layers.
ASOC represents the vectorized
state $\rho_k$ and observable $O_k$  as matrix product states
(MPS)~\cite{schollwock2011} of bond dimension at most $\chi$.
It alternates between forward sweeps from $\rho_0$ and backward
sweeps from $O_K=O$ [Fig.~\ref{fig:schematic}(a)]. At each cut,
the state or observable from the preceding sweep serves as the
environment for compressing the other.

Figure~\ref{fig:schematic}(b) illustrates the compression of
$W_k\rho_{k-1}$ to $\rho_k$ with $O_k$ as the environment.
At each spatial cut of $\rho_k$, the open $O_k$ leg of the reduced transition
matrix (RTM)~\cite{carignano2024rtm,grassi2026rtm,carignano2026sweeps,ouyang2026hubbard} (left grey box in Fig.~\ref{fig:schematic}(b))
selects at most $\chi$ independent directions for the bottom projector insertion in $W_k \rho_{k-1}$. Using this projector
preserves the overlap with $O_k$.
See Supplemental
Sec.~\ref{sm:projectors} and Fig.~\ref{fig:asoc-projector} for
details of the projector construction.

At exact self-consistency, the overlap $\bbra{O_k}\rho_k\rangle\!\rangle$
is independent of the cut. We take the overlap
at the final cut of the last forward sweep as our estimate.
The MPS follows a snake path on
each Ising lattice. For $N$ spins and $K$ layers represented
by matrix product operators (MPOs) of bond dimension $D_W$,
the computational cost of a forward or backward sweep scales
as $O(KN[D_W\chi^3+D_W^2\chi^2])$.

\begin{figure}[!t]
\centering
\includegraphics[width=\columnwidth]{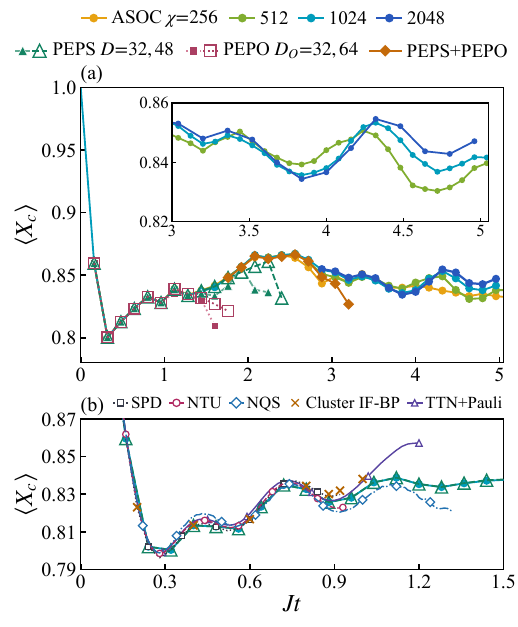}
\caption{Central magnetization on the open $11\times11$ Ising lattice
after a quench to the critical point. (a) Results from ASOC
(circles), PEPS with simple update (triangles),
thermal-weighted PEPO (squares), and hybrid PEPS+PEPO (diamonds).
See Supplemental Sec.~\ref{sm:tfim} for simulation details.
The hybrid calculation evolves the $D=48$ PEPS forward to
$Jt=1.68$ and the $D_O=32$ PEPO backward from the target time to the same cut.
For PEPS and PEPO, filled symbols indicate the smaller bond dimension
and open symbols the larger one.
The inset enlarges the ASOC curves for $\chi=512$--2048 and $3\le Jt\le5$.
(b) Comparison of ASOC ($\chi=1024$) and PEPS ($D=48$) with
sparse Pauli dynamics (SPD)~\cite{begusic2024spd}, infinite PEPS with the neighborhood tensor update (NTU iPEPS, $D=12$)~\cite{dziarmaga2021ntu},
neural quantum states (NQS) on a $10\times10$ torus~\cite{schmitt2020},
cluster influence-functional belief propagation (IF-BP)~\cite{park2025ifbp} and tree tensor networks combined with Pauli propagation (TTN+Pauli)~\cite{hu2026hybrid} (digitized).}
\label{fig:tfim}
\end{figure}

\textit{Critical field quench on the $11\times11$ Ising lattice.}---We first consider the transverse-field Ising
Hamiltonian on an open $11\times11$ square lattice [Fig.~\ref{fig:tfim}],
\[
 H=-J\sum_{\langle ij\rangle}Z_iZ_j-h\sum_i X_i .
\]
Starting with all spins polarized along $+x$, we quench to
the critical field $h/J=3.04438$~\cite{blote2002cluster} and measure the central magnetization $\langle X_c\rangle$. This has become a standard test system for numerical simulation, with
previous studies using tensor networks, neural quantum states, linked-cluster expansions~\cite{czarnik2019time,dziarmaga2021ntu,dziarmaga2022gtu,wu2025tvmc,krinitsin2025,park2025ifbp,schmitt2020,vandewalle2025tnqg,sinibaldi2026tnqg,chen2026ctwf,solinas2026jvmc,richter2020nlce} and Pauli dynamics~\cite{begusic2024spd,hu2026hybrid}.
We simulate the dynamics using a second-order Trotter step $J\Delta t=0.04$.

Using bond dimensions up to $\chi=2048$, we find that ASOC produces well converged dynamics up to $Jt\approx 5$, with an initial drop,
recovery, and subsequent prethermal oscillations.
Doubling $\chi$ from 512 to 1024 changes the central
magnetization by at most about $0.01$ up to $Jt\simeq5$.
The late-time results for $\chi=1024$ and $2048$ differ by at most
about $0.005$ [Fig.~\ref{fig:tfim}(a)].

For context, we also show evolution results from other techniques. Figure~\ref{fig:tfim}(b) compares representative results from previous studies~\cite{begusic2024spd,hu2026hybrid,dziarmaga2021ntu,schmitt2020,park2025ifbp}, which show good agreement up to $Jt\simeq1.0$. Thus compared to prior work, ASOC extends the reliable simulation time by a factor of $\simeq 5$.
We also show new tensor network simulations using
projected entangled pair state
(PEPS)~\cite{verstraete2004peps} forward evolution with simple update~\cite{jiang2008simple} and bond dimension up to $D=48$;
a Heisenberg picture $X_c$ projected entangled pair operator (PEPO) backward evolution
with bond dimension up to $D_O=64$ (using a new thermal-weighted
compression scheme
[Supplemental Sec.~\ref{sm:thermal}]); and a hybrid PEPS+PEPO evolution.
Contracting these multilayer networks with a boundary MPS is costly
and requires a large bond dimension $\chi$ for convergence.
We use the nested tensor network construction~\cite{xie2017nested}
to map these multilayer networks onto single-layer networks.
Combined with successive randomized compression (SRC)--RTM~\cite{ouyang2026hubbard,camano2026src},
this allows us to obtain converged contractions at large $D$ with
moderate boundary bond dimensions $\chi$ [Supplemental Sec.~\ref{sm:hybrid}].
The PEPS and
PEPO results agree with ASOC to within $0.01$ through
$Jt\simeq2.2$ and $1.4$, respectively. The hybrid PEPS+PEPO scheme, which contracts the two at an intermediate time,
extends this agreement to $Jt\simeq3.0$.
Although the tensor network architectures differ, we find that relative to our own more standard but state-of-the-art simulations, ASOC further extends the reliable regime of evolution by a factor of $\approx 1.5$--$2$.

\begin{figure}[!t]
\centering
\includegraphics[width=\columnwidth]{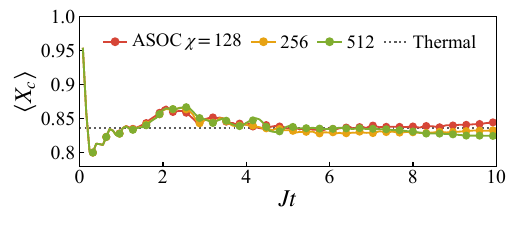}
\caption{Long-time evolution of the central magnetization for the
quench in Fig.~\ref{fig:tfim}. The dotted line shows the Gibbs average
at $\beta J=0.58$, computed using a PEPO representation of $\rho_\beta$
with bond dimension $D_\rho=8$.}
\label{fig:tfim-long}
\end{figure}

To test ASOC at longer times, we extend the simulations on the
$11\times11$ lattice to $Jt\simeq10$ for $\chi=128$, $256$, and $512$
[Fig.~\ref{fig:tfim-long}].
(Long time benchmarks on the $6\times6$ lattice, where exact evolution is feasible, are shown in Supplemental Fig.~\ref{fig:snake-open}(c)).
Although the late-time oscillations are not
fully converged in $\chi$, all three ASOC curves reach a plateau near
the Gibbs average corresponding to the initial energy.

\begin{figure}[!t]
\centering
\includegraphics[width=\columnwidth]{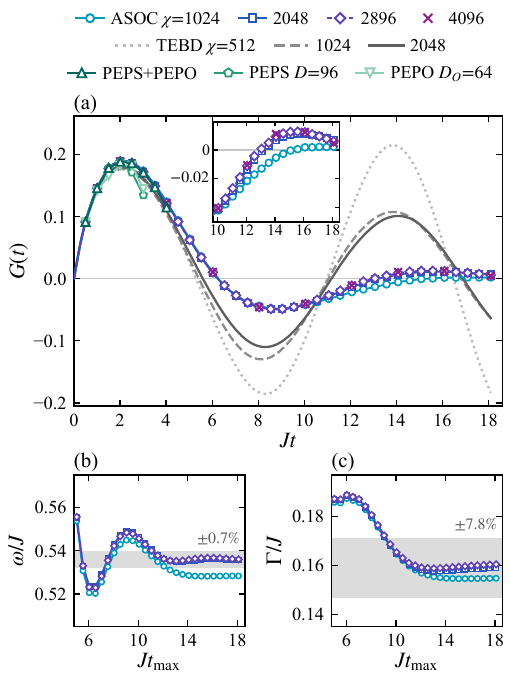}
\caption{Lowest magnon mode of the 97-qubit $XY$ lattice.
(a) Response function $G(t)$.
Symbols with curves show ASOC at $\chi=1024$, 2048 and 2896, and crosses show $\chi=4096$.
Gray lines show time-evolving block decimation (TEBD).
Open green triangles show hybrid PEPS+PEPO evolution with PEPS $D=96$ and PEPO $D_O=64$ (Supplemental Sec.~\ref{sm:xy-peps}).
Pentagons and inverted triangles show PEPS and PEPO evolution alone.
The inset enlarges ASOC for $Jt\ge10$.
(b) Frequency $\omega$ and (c) decay rate $\Gamma$ extracted from $G(t)$ up to the final time $t_{\max}$ [Eq.~\eqref{eq:xy-freq}].
Gray bands show the median relative errors of $0.7\%$ and $7.8\%$ reported in Ref.~\cite{andersen2026magnon}, centered on our results $\omega=0.536J$ and $\Gamma=0.159J$.}
\label{fig:magnon}
\end{figure}

\textit{Magnon dynamics in the 97-qubit $XY$ model.}---In
a recent experiment, Google Quantum AI simulated the response of magnon modes using analog $XY$ evolution interleaved with digital $Z$ rotations across 97 qubits of the Willow processor~\cite{andersen2026magnon}.
This decay of a collective excitation provides a different test of quench dynamics.
Following their protocol, we simulate the uniform $XY$ model on a 97-site diamond-shaped square lattice with open boundaries [Fig.~\ref{fig:magnon}],
\[
 H=\frac{J}{2}\sum_{\langle ij\rangle}(X_iX_j+Y_iY_j).
\]
Note that the quantum processor has small deviations from the $XY$ model and these parameters are learnt in the experiment~\cite{andersen2026magnon}; however, as the couplings are not available, we use uniform couplings here, which are also used in Google's own classical verification simulations even though they may not perfectly represent the device.

For the preparation of the initial state, we also follow the protocol used in the experimental accuracy benchmarks and classical complexity estimates of Ref.~\cite{andersen2026magnon}.
Starting from a N\'eel state, we apply a short $XY$ evolution and a staggered $Z$ rotation and one of two opposite kicks $K_\pm$ that excite the lowest magnon mode [Supplemental Sec.~\ref{sm:xy}].
The magnon response function $G(t)$ is then defined as the difference of local magnetizations from evolving two states with opposite kicks ($K_\pm$) under $H$,
\[
G(t)=\sum_j f_j
\left(\langle Z_j(t)\rangle_+-\langle Z_j(t)\rangle_-\right),
\]
where $f_j$ is the spatial profile of this lowest mode. We Trotterize the continuous-time evolution with $J\Delta t=0.04\pi$ [Supplemental Sec.~\ref{sm:xy}].

The lowest magnon mode oscillates slowly, and resolving its frequency and decay rate requires evolving for long times, after which the state can be highly entangled~\cite{andersen2026magnon}.
Ref.~\cite{andersen2026magnon} studied this mode using MPS with time-evolving block decimation (TEBD)~\cite{vidal2004tebd} and the time-dependent variational principle (TDVP)~\cite{haegeman2011tdvp,haegeman2016unifying}, as well as projected entangled pair states (PEPS) with belief propagation~\cite{alkabetz2021bp,tindall2023bp}, on a lattice of up to 60 qubits.
They found that the resources required grow rapidly with system size or evolution time.
In particular, for the 97-qubit lattice, it was estimated that conventional tensor-network simulations could not feasibly reach the achieved experimental precision for such low-frequency magnon modes~\cite{andersen2026magnon}.

We first compare the ASOC dynamics with other tensor-network approaches for the 97-qubit lattice in Fig.~\ref{fig:magnon}.
The PEPS ($D=96$) and PEPO ($D_O=64$) results fall below the ASOC curve around the first peak, while the hybrid PEPS+PEPO tracks ASOC up to around $Jt=4$, beyond which it becomes too costly to converge [Supplemental Sec.~\ref{sm:xy-peps}].
TEBD gives a similar first peak but differs in its subsequent oscillations, which remain unconverged with the largest bond dimension.
Relative to the height of the first peak, the ASOC curve varies only by $3\%$ between $\chi=2048,2896$ and $4096$ for $Jt$ from 0 to 18, illustrating its convergence.

We then use the experimental protocol in Ref.~\cite{andersen2026magnon} to extract the frequency $\omega$ and decay rate $\Gamma$ of the lowest magnon mode using the Fourier transform of $G(t)$ up to a final time $t_{\max}$ [Supplemental Sec.~\ref{sm:xy-freq}].
{Both quantities become stable once $t_{\max}$ exceeds about one oscillation period, $Jt_{\max}\simeq12$ [Figs.~\ref{fig:magnon}(b) and \ref{fig:magnon}(c)], while we evolve to $Jt\simeq18$, well beyond this time.}
We obtain a frequency $\omega=0.536 J$ and decay rate $\Gamma=0.159J$, and $\omega$ and $\Gamma$ change only by about 0.3\% and 2\% when $\chi$ is increased from 2048 to 2896 and $Jt_{\max}$ is varied from 14 to 18.
For comparison, the median relative error of the same quantities in the quantum experiment is 0.7\% and 7.8\% respectively, based on benchmarks against exact simulations on up to 31 qubits, and is mainly attributed to errors in pulse control and Hamiltonian learning.

\begin{figure}[!t]
\centering
\includegraphics[width=\columnwidth]{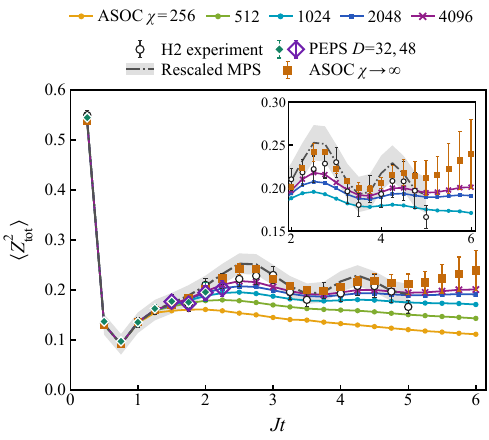}
\caption{Squared magnetization on the $7\times8$ Ising torus.
Lines show ASOC results for $\chi=256$ to $4096$.
Black bars give
Quantinuum H2 standard errors~\cite{haghshenas2026}.
The dash-dotted curve shows fidelity-rescaled MPS at $\chi=4096$~\cite{mandra2026mps}.
Gray shading shows
the estimated maximum absolute error of fidelity-rescaled MPS over
20 steps ($\pm0.021$)~\cite{mandra2026mps}.
Orange squares show ASOC extrapolations to $\chi\to\infty$
with error bars.
Filled dark green diamonds show PEPS at $D=32$ and open
purple diamonds at $D=48$
(Supplemental Sec.~\ref{sm:peps-digital}).
The inset shows $Jt\ge2$ with ASOC curves for $\chi=1024,2048,4096$.
}
\label{fig:quantinuum}
\end{figure}

\textit{Quench dynamics on the $7\times8$ Ising torus.}---Finally, we benchmark ASOC against measurements from a 56-qubit
experiment on Quantinuum's H2 processor~\cite{haghshenas2026}.
The Floquet circuit simulates the Ising Hamiltonian
\[
 H=-J\sum_{\langle ij\rangle}Z_iZ_j+2J\sum_i X_i
\]
on a $7\times8$ torus [Fig.~\ref{fig:quantinuum}].
Following the experimental protocol for the intermediate-temperature
quench near the thermal transition, we tilt each spin by $\pi/18$
from $+z$ toward $+x$. After each of the 20 symmetric Trotter steps
with $J\Delta t=0.25$, we measure the squared magnetization
$\langle\Ztot^2\rangle$, where $\Ztot=56^{-1}\sum_j Z_j$. The experiment uses periodic boundary conditions to reduce boundary effects~\cite{haghshenas2026}; both the torus and this observable make the problem harder for tensor network methods.

The original study~\cite{haghshenas2026} benchmarked
neural quantum states, sparse Pauli dynamics, PEPO and PEPS evolution,
obtaining converged results up to $Jt\simeq2$ with PEPS evolved
using belief propagation~\cite{alkabetz2021bp,tindall2023bp}.
Our independent PEPS calculations agree with the experimental
measurements through $Jt=2$ at $D=32$ and $Jt=2.25$ at $D=48$
(Supplemental Sec.~\ref{sm:peps-digital}).
A Google Quantum AI effort~\cite{mandra2026mps}, while not obtaining converged simulation results for the observable,
was able to reproduce the dynamics at longer times through
an empirical rescaling of the MPS results at $\chi=4096$.
The MPS value was multiplied by a power of the estimated
fidelity. The rescaling exponent was determined from an empirical
relation fitted to exact simulations of up to 36 qubits. The rescaled results then agreed with
the experiment within the estimated uncertainty through $Jt=5$.
A hybrid of MPS and Pauli propagation with a similar rescaling at $\chi=2048$ simulated out to $Jt=5.5$, but without an estimate of the systematic error~\cite{xu2026healed}.
Very recently, a heating-corrected Floquet Gibbs ensemble was also shown to reproduce the
late-time plateau~\cite{wang2026thermal}.

With ASOC, we are able to accurately simulate the circuit dynamics to long times without rescaling.
At $\chi=4096$, ASOC agrees with our PEPS results
through $Jt=2.25$ [Fig.~\ref{fig:quantinuum}]. For $2\le Jt\le5$,
the estimates at this bond dimension fall within or at the edge of the experimental
error bars except at $Jt=3$ and $5$. At $Jt=5$, the ASOC simulation
already lies above the experimental error bar at $\chi=2048$
and rises to $0.195$ at $\chi=4096$, compared with
$0.166\pm0.013$ on H2, while staying in the center of
the fidelity-rescaled MPS result of Ref.~\cite{mandra2026mps}.

We then extrapolate our ASOC results to infinite bond dimension at each
step using five values of $\chi$ from 256 to 4096
(Supplemental Secs.~\ref{sm:digital} and~\ref{sm:fits}).
At $Jt=3$, extrapolation brings the ASOC estimate within the
experimental error bar. At $Jt=5$, however, the estimate rises
to $0.21\pm0.02$, increasing the discrepancy with the H2 quantum simulation.
Across all 20 experimental steps, the ASOC
extrapolations agree with the fidelity-rescaled MPS results~\cite{mandra2026mps}
within the uncertainties shown in Fig.~\ref{fig:quantinuum}.
ASOC also allows us to extend the simulation
beyond
the experimental window to $Jt=6$, where extrapolation
to infinite bond dimension gives $\langle\Ztot^2\rangle=0.24\pm0.04$.

\textit{Analysis.}---The main conceptual difference in ASOC compared to other tensor-network evolution methods is the use of self-consistent compression of the state and observable. To assess the role of this two-sided compression in
ASOC, we compare it with one-sided compression, in which the state and
observable evolve independently. For either scheme, define the
truncation residuals
$\Delta\rho_k=W_k\rho_{k-1}-\rho_k$ and
$\Delta O_k=W_k^\dagger O_k-O_{k-1}$. At fixed circuit depth,
expanding Eq.~\eqref{eq:value} in these residuals gives
an error decomposition similar to that of Ref.~\cite{kim2026dynamical},
\begin{equation}
 \langle O\rangle(T)=\bbra{O}\rho_K\rangle\!\rangle
   +\sum_k\bbra{O_k}\Delta\rho_k\rangle\!\rangle
   +\mathcal{O}(\Delta O\,\Delta\rho).
 \label{eq:residual}
\end{equation}
In ASOC, the RTM projector preserves the overlap with $O_k$,
so $\bbra{O_k}\Delta\rho_k\rangle\!\rangle=0$ at each step
[Fig.~\ref{fig:schematic}(b)]. This means that ASOC falls in the family of methods which achieve a bilinear error in the state and observable residuals.

With one-sided compression, the second term in Eq.~\eqref{eq:residual}
need not vanish. Thus to compare the two schemes on an equal footing, we
include this term in the one-sided observable estimate so that both errors
are bilinear in the residuals. The resulting
estimate has the same inclusion--exclusion structure as the sum formula
in tensor-network cluster expansions~\cite{gray2026loopcluster,midha2026expansions,tindall2026bp},
\begin{equation}
 \langle O\rangle_{\rm sum}(T)
 =\sum_{k=1}^K\bbra{O_k}W_k\kket{\rho_{k-1}}
  -\sum_{k=1}^{K-1}\bbra{O_k}\rho_k\rangle\!\rangle .
 \label{eq:sum-formula}
\end{equation}

\begin{figure}[!t]
\centering
\includegraphics[width=\columnwidth]{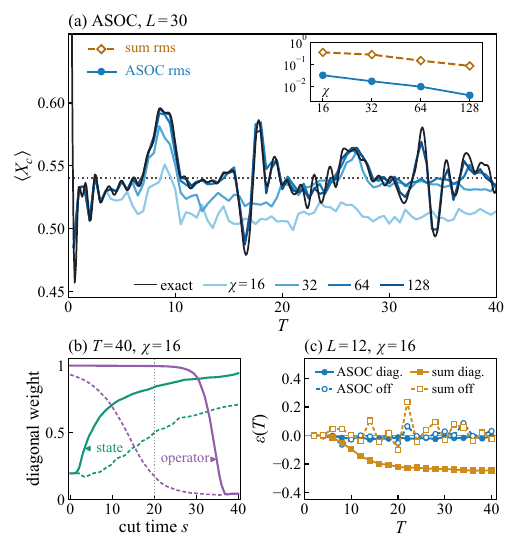}
\caption{Magnetization dynamics and compression errors in the mixed-field Ising chain.
(a) Central magnetization for $L=30$ from ASOC (blue) and exact
evolution (black). The dotted line shows the time average of the exact
magnetization. The inset compares the rms errors of ASOC and the
sum formula.
(b) Diagonal weights of the density matrix $\rho_k$ (green) and
observable $O_k$ (purple) as a function of cut time $s$ at $T=40$.
Each weight is the fraction of the squared Frobenius norm carried by
the diagonal elements in the eigenbasis of $U(\Delta t)$.
Solid lines show ASOC and dashed lines show one-sided compression.
The dotted line marks $s=T/2$.
(c) Diagonal (solid) and off-diagonal (dashed) contributions to the
magnetization error $\epsilon(T)$ for ASOC (blue circles) and the sum
formula (orange squares). Panels (b) and (c) use $L=12$ and $\chi=16$.}
\label{fig:chain-analysis}
\end{figure}

We compare the resulting errors in the one-dimensional
mixed-field Ising model~\cite{banuls2011thermalization,carignano2024rtm}
\[
 H=J\sum_{j=1}^{L-1}Z_jZ_{j+1}
   +\sum_j(h_xX_j+h_zZ_j),
\]
with $(J,h_x,h_z)=(-1,1.05,-0.5)$ and open boundaries.
In one dimension, the Hamiltonian retains its
nearest-neighbor form in the MPS representation, and exact
diagonalization of $U(\Delta t)$ is feasible for small $L$.
Starting from $|{+x}\rangle^{\otimes L}$, we measure $\langle X_c\rangle$
using symmetric Trotter steps of $\Delta t=0.05$.
For both methods, the magnetization error $\epsilon(T)$ is the
computed magnetization minus the exact value for the same Trotter circuit.

On 30 sites, the two-sided compression in ASOC yields a smaller root-mean-square (rms) error
than the one-sided compression and sum formula at every $\chi$ shown in Fig.~\ref{fig:chain-analysis}(a).
Even at small $\chi$, where individual oscillations are poorly resolved,
the mean magnetization obtained with ASOC remains close to the exact
time average.

To understand this improvement, we compare ASOC with one-sided
compression on a twelve-site chain. At late times, both methods give
similarly large relative Frobenius errors for the density matrix and
observable at the circuit midpoint [Supplemental Fig.~\ref{fig:chain-errors}(a)].
However, the fraction of the squared Frobenius norm carried by
diagonal elements in the eigenbasis of the one-step evolution operator
$U(\Delta t)$ differs between the two methods.
Figure~\ref{fig:chain-analysis}(b) shows how this fraction varies
with the cut time $s$ for $T=40$ and $\chi=16$.
Near the midpoint, both $\rho_k$ and $O_k$ have larger diagonal
weights under ASOC than under one-sided compression, suggesting
stronger dephasing under two-sided compression. In the eigenbasis of $U(\Delta t)$,
we decompose the state and observable residuals into diagonal and
off-diagonal parts. This gives the corresponding contributions to
the magnetization error,
$\epsilon(T)=\epsilon_{\rm diag}(T)+\epsilon_{\rm off}(T)$.
Compared with one-sided compression and the sum formula,
ASOC reduces the rms off-diagonal error but more substantially
reduces the diagonal error [Fig.~\ref{fig:chain-analysis}(c) and
Supplemental Fig.~\ref{fig:chain-errors}(b)], suggesting that it
preferentially captures the diagonal contribution at small $\chi$.

\textit{Conclusion and discussion.}---In ASOC the state and
observable guide each other's compressed dynamics through successive
forward and backward sweeps. The retained subspaces are thus
tailored to both the initial state and the target observable. As we have shown through numerical experiments, this simple idea allows us to extend the timescale of faithful classical simulation of quantum quenches substantially beyond prior approaches.

The classical simulation of quantum quenches is predicated on the existence of representations which faithfully capture the observable information while discarding other irrelevant degrees of freedom. Our work with ASOC illustrates that such representations exist up to quite long times. The analysis suggests that ASOC constructs a dynamics which preferentially dephases off-diagonal energy information. Although we have implemented ASOC within an MPS ansatz, the above statement naturally applies to other tensor network geometries. For example, applying self-consistent compression to PEPS and PEPO bonds using their full spatial-temporal environment is an obvious generalization, which has many connections to existing improved tensor-network contraction techniques~\mbox{\cite{wang1997tmrg,shibata1997tmrg,xie2009srg,huang2011biorthogonal,woolls2026mpbp}}. This would provide a path to simulations of dynamics on even larger 2D lattices, and perhaps even longer times. An open question is whether the type of compression constructed by ASOC, which we have shown to perform well for local (1- and 2-point) observables, also captures information in physically relevant higher-order correlation functions, such as out-of-time-order
correlators~\cite{nahum2018spreading,google2025otoc}.

In the context of quantum simulation, our results demonstrate that the classical simulation of
local observables in quantum quenches is competitive with quantum simulation at the limit of current fidelities. These techniques can thus be used to supply reliable benchmarks for ongoing experiments.
Future fault-tolerant quantum simulations are expected to access dynamical regimes and measurements that lie beyond any classical simulation. From the perspective of understanding quantum quenches with quantum advantage, the question then shifts to whether such regimes and observables remain interesting from a physical perspective.

\section*{Data and code availability}
The data and code supporting this work are available at Ref.~\cite{chi2026asoc}.

\section*{Acknowledgments}
We thank Jacek Dziarmaga and Markus Schmitt for sharing their numerical data, and Haimeng Zhao, Feng Pan, and Johnnie Gray for helpful discussions.
This work was supported by the U.S. Department of Energy, Office of Science,
under Award No.~\mbox{DE-SC0025572} as part of the Quantum Utility
through Advanced Computational Quantum Algorithms (QUACQ)
collaboration within the Accelerated Research in Quantum Computing
Centers program.
Computations used resources of the Caltech Resnick High Performance
Computing Center and the National Energy Research Scientific Computing
Center (NERSC), a U.S. Department of Energy Office of Science User
Facility at Lawrence Berkeley National Laboratory supported under
Contract No.~\mbox{DE-AC02-05CH11231}.

The authors used OpenAI Codex and Anthropic Claude Code to assist
with software development, data analysis, figure preparation,
scientific discussions, and manuscript preparation. The authors take
responsibility for the results and the final manuscript.

\interlinepenalty=10000
\linespread{0.95}\selectfont
\bibliography{refs}
\clearpage
\linespread{1}\selectfont
\onecolumngrid
\interlinepenalty=0
\section*{Supplemental Material}
\setcounter{secnumdepth}{2}
\setcounter{section}{0}
\raggedbottom
\setcounter{figure}{0}
\renewcommand{\thefigure}{S\arabic{figure}}
\renewcommand{\theHfigure}{supp.\arabic{figure}}
\setcounter{equation}{0}
\renewcommand{\theequation}{S\arabic{equation}}
\renewcommand{\theHequation}{supp.\arabic{equation}}
\linespread{0.96}\small
\makeatletter
\renewcommand{\subsection}{\@startsection{subsection}{2}{\z@}%
  {10pt plus 2pt minus 1pt}{6pt}{\normalfont\small\bfseries\centering}}
\makeatother
\setlength{\intextsep}{6pt plus 1pt minus 1pt}
\setlength{\dbltextfloatsep}{10pt plus 2pt minus 2pt}
\setlength{\dblfloatsep}{8pt plus 2pt minus 2pt}
\setlength{\textfloatsep}{10pt plus 2pt minus 2pt}
\setlength{\abovedisplayskip}{5pt plus 2pt minus 2pt}
\setlength{\belowdisplayskip}{5pt plus 2pt minus 2pt}
\section{ASOC algorithm and error analysis}
\label{sm:asoc}
\subsection{Alternating sweeps and bond compression}
\label{sm:projectors}

ASOC contracts Eq.~\eqref{eq:value} by alternating forward and backward
sweeps with RTM compression~\cite{ouyang2026hubbard}.
At the cut after layer $k$, two MPS of bond dimension at most $\chi$
meet. The state $\rho_k$ approximates $\rho_0$ evolved forward through the
first $k$ layers. The observable $O_k$ approximates $O$ evolved
backward through the remaining $K-k$ layers.
For the Ising models, we choose the normalized
Pauli basis $\{I,X,Y,Z\}/\sqrt{2}$ to represent $\rho_k$ and $O_k$ as real
MPS and $W_k$ as a real MPO.
For the 97-qubit $XY$ model, we use the computational basis
$\{|a\rangle\langle b|\}_{a,b=0,1}$ to exploit the $U(1)$ symmetry
associated with the conservation of $\sum_j Z_j$
(Sec.~\ref{sm:xy-asoc}).

We call one traversal of the circuit in either time direction a
half-sweep.
An initial forward sweep from $\rho_0$ with successive deterministic
compression~\cite{milbradt2026sdc} supplies the states that guide the first
backward sweep from $O$ [Fig.~\ref{fig:schematic}(a)].
Each subsequent half-sweep starts from $O$ or $\rho_0$ and uses
the MPS saved during the preceding half-sweep as guides. At layer $k$,
$\rho_{k-1}$ guides the compression of $W_k^\dagger O_k$ to $O_{k-1}$
on the backward sweep, and $O_k$ guides the compression of
$W_k\rho_{k-1}$ to $\rho_k$ on the forward sweep. To save memory in large simulations,
we can store the guide MPS at reduced precision while performing contractions
in double precision. We track normalization factors logarithmically.

\begin{figure}[!htbp]
\centering
\includegraphics[width=.97\linewidth]{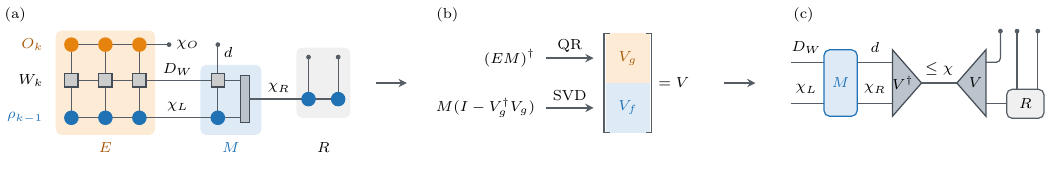}
\caption{Construction of the projector in Fig.~\ref{fig:schematic}(b).}
\label{fig:asoc-projector}
\end{figure}

Both sweeps use the same RTM compression.
As an example, Fig.~\ref{fig:asoc-projector} illustrates a forward
update in which we compress $W_k\rho_{k-1}$ to $\rho_k$ from right to
left using $O_k$ as the guide.

We compress each bond by inserting a projector $\Pi=V^\dagger V$
[Fig.~\ref{fig:schematic}(b)] constructed from the partial contraction
$EM$ in Fig.~\ref{fig:asoc-projector}(a). A preliminary left-to-right
pass contracts $O_k$ with $W_k\rho_{k-1}$ and stores the left
environment $E$ at each bond. On the return pass, the local tensors
of $W_k$ and $\rho_{k-1}$ absorb the factor from the right (gray bar)
to form $M$. Since $EM$ has only $\chi_O\leq\chi$ rows, we can retain
its entire row space. The projector onto the row space of $EM$ is
independent of the gauge on the open bond of $O_k$, so no prior
canonicalization of $O_k$ is required.
For full row rank, a QR decomposition of $(EM)^\dagger$
gives an orthonormal basis $V_g$ for the row space of $EM$
[Fig.~\ref{fig:asoc-projector}(b)].
To accelerate this step, we use CholeskyQR2~\cite{fukaya2014choleskyqr2},
falling back to Householder QR when the Cholesky factorization is
unreliable.

If $V_g$ has $\chi$ rows, then $V=V_g$. When $\chi_O<\chi$
or $EM$ is rank deficient, we supplement $V_g$ with the leading right
singular vectors $V_f$ of $M(I-V_g^\dagger V_g)$ up to a total of
$\chi$ rows and reorthogonalize the combined basis to obtain $V$.
For large matrices, we compute $V_f$ by randomized SVD~\cite{halko2011}.
The projector $\Pi=V^\dagger V$ acts jointly on the physical leg and the
bond to the right block $R$ [Fig.~\ref{fig:asoc-projector}(c)].
Since $V$ retains the row space of $EM$, $EM\Pi=EM$ up to numerical
thresholds, preserving the overlap with $O_k$.
Writing $M\Pi=(MV^\dagger)V$, we keep $V$ as the MPS tensor
at the current site and pass $MV^\dagger$ to the next site on the left.
Since $VV^\dagger=I$, the resulting $\rho_k$ is right-canonical.
Reversing direction for the next layer lets us compress $W_{k+1}\rho_k$
without an extra canonicalization pass.
Over the full circuit, the state and observable guide each other
in alternating forward and backward sweeps.
We continue until the overlap changes by less than a prescribed
threshold between successive forward sweeps or we reach the sweep limit.
At exact self-consistency, all cuts give the same overlap.
We estimate $\langle O\rangle(T)$ from the final overlap
$\bbra{O}\rho_K\rangle\!\rangle$ of the last forward sweep.

Once the sweeps converge at one target time, we extend the circuit
to the next time point by inserting additional Trotter steps between $W_K$ and $O$.
We propagate $\rho_K$ through the new layers. The observables saved from the last layers of the shorter
circuit guide these updates.
We then resume alternating sweeps over the full circuit, starting
from $O$. For $O=X_c$, the additional directions $V_f$ allow $\rho_K$
to retain more than the single direction supplied by $X_c$ at each
bond. After extending the circuit, cut $K$ becomes an interior cut.
On the next backward sweep, the enlarged bond space of $\rho_K$
allows the RTM to select more than one direction when compressing
$W_{K+1}^\dagger O_{K+1}$ to $O_K$.

\subsection{1D mixed-field Ising model}
\label{sm:chain-errors}

\begin{figure}[!htbp]
\centering
\includegraphics[width=.92\linewidth,trim=0 2 0 1,clip]{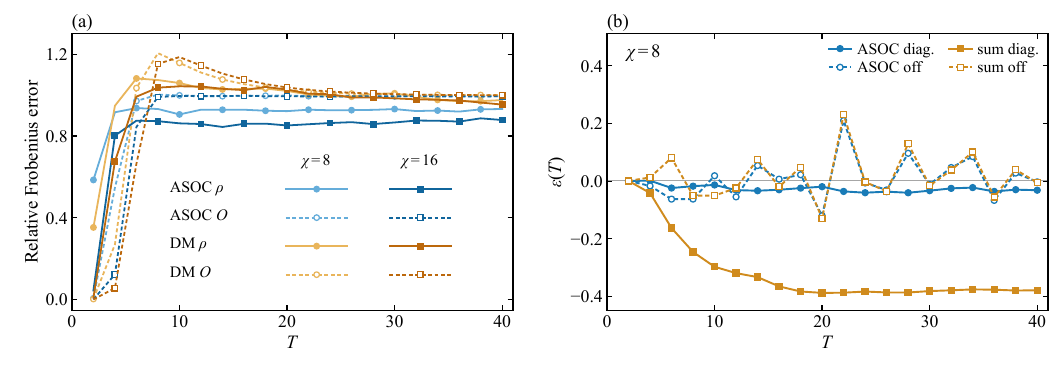}
\caption{Twelve-site mixed-field Ising chain.
(a) Relative Frobenius errors of the density matrix and observable at $s=T/2$
for ASOC and independent DM compression. Circles and squares denote $\chi=8$
and $16$, respectively. (b) Diagonal and off-diagonal contributions to the
magnetization error for ASOC and the sum formula at $\chi=8$.}
\label{fig:chain-errors}
\end{figure}

In Figs.~\ref{fig:chain-analysis}(a--c) and~\ref{fig:chain-errors},
we use the same maximum bond dimension $\chi$ for the density matrix and
the observable in both ASOC and the independent evolutions entering the sum formula.
At each target time, ASOC uses 4 to 12 half-sweeps.
We stop when the mean of $\bbra{O_k}\rho_k\rangle\!\rangle$ over all $K+1$ cuts
changes by less than $10^{-3}$ between successive forward sweeps
or when we reach the limit of 12 half-sweeps.

At small $\chi$, the magnetization estimate
$\bbra{X_c}\rho_K\rangle\!\rangle$ can fluctuate from one sweep to the next.
For $L=30$, the standard deviation across forward sweeps at fixed $T$
was below $0.01$ throughout. For $L=12$ and $\chi=8,16$, it was typically
below $0.01$ but reached about $0.04$ at a few target times.
These fluctuations do not affect the qualitative conclusions of Fig.~\ref{fig:chain-analysis}.

To evaluate the sum formula in Eq.~\eqref{eq:sum-formula}, we evolve $\rho_0$
forward and $X_c$ backward independently, compressing each after every
Trotter step with the density-matrix (DM) method in \texttt{quimb}~\cite{gray2018quimb}.

On twelve sites, we obtain exact references at $s=T/2$ by evolving
$\rho_0$ forward and $X_c$ backward through the same Trotter circuit without
truncation. At late times, the relative Frobenius errors of both the density
matrix and the observable approach unity for ASOC and independent DM compression
[Fig.~\ref{fig:chain-errors}(a)].
Figure~\ref{fig:chain-errors}(b) shows the error decomposition at $\chi=8$
for comparison with $\chi=16$ in Fig.~\ref{fig:chain-analysis}(c).
At both bond dimensions, ASOC gives a much smaller rms diagonal error
than the sum formula, and it also reduces the rms off-diagonal error.

\section{Square-lattice transverse-field Ising model}
\label{sm:tfim}

\subsection{ASOC setup}
\label{sm:critical}
\begin{figure}[!htbp]
\centering
\includegraphics[width=\textwidth]{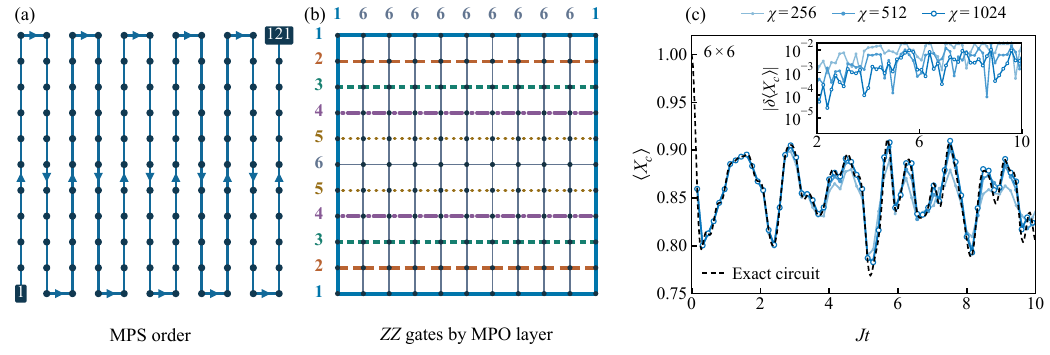}
\caption{(a) MPS site order on the open $11\times11$ lattice.
(b) The six MPO layers of $ZZ$ gates in one Trotter step.
Numbers along the left and top edges label the layers of the
horizontal and vertical gates, respectively.
(c) ASOC and exact dynamics (black dashed) on the $6\times6$
lattice. The inset shows the absolute error.}
\label{fig:snake-open}
\end{figure}

For the open $11\times11$ lattice in Fig.~\ref{fig:tfim}, we use the
symmetric second-order Trotter step
\[
 U(\Delta t)=
 \left(\prod_i e^{ih\Delta t X_i/2}\right)
 \left(\prod_{\langle ij\rangle} e^{iJ\Delta t Z_i Z_j}\right)
 \left(\prod_i e^{ih\Delta t X_i/2}\right),
 \qquad J\Delta t=0.04.
\]
We order the MPS sites along a snake path that starts at the lower left
and traverses successive columns in alternating directions
[Fig.~\ref{fig:snake-open}(a)]. The commuting $ZZ$ gates of each Trotter
step form six MPO layers [Fig.~\ref{fig:snake-open}(b)].
The first layer covers the perimeter, layers 2--5 each cover two
horizontal rows of gates, and the sixth covers the central row and
the remaining vertical bonds. The first and last layers also absorb
the field half-steps. With this grouping, at most two $ZZ$ gates
cross any MPS bond in each layer. After folding, each layer $W_k$ has
MPO bond dimension $D_W\leq 16$.

At each target time, we perform 4 to 12 half-sweeps at the target bond dimension.
We average $\bbra{O_k}\rho_k\rangle\!\rangle$ over all $K+1$ cuts and
stop if this mean changes by less than $10^{-3}$ between successive forward sweeps
or when we reach the limit of 12 half-sweeps.
To reduce memory usage, we use $\mathbb Z_2$ spin-flip symmetry blocks
for $\chi=1024$ at $Jt>2$ and for all $\chi=2048$ points.
At the longest time simulated at both bond dimensions ($Jt=4.96$),
a forward or backward RTM sweep on a single NVIDIA H200 took about
one hour at $\chi=1024$ and four hours at $\chi=2048$.

On the $6\times6$ lattice, we benchmark ASOC against exact evolution
up to $Jt\simeq10$. At the largest bond dimension tested, $\chi=1024$,
the maximum relative error in the central magnetization is $1.2\%$
[Fig.~\ref{fig:snake-open}(c)].

\subsection{Thermal-weighted PEPO compression}
\label{sm:thermal}
During the backward evolution of $X_c$, we use belief propagation
(BP)~\cite{alkabetz2021bp,tindall2023bp,tindall2026bp}
to compress the PEPO after each Trotter step
(Sec.~\ref{sm:critical}).
Motivated by the eigenstate thermalization hypothesis~\cite{rigol2008thermalization},
we replace the squared Frobenius error $\|\Delta O_k\|_F^2$ of standard
lazy 2-norm belief propagation (L2BP)~\cite{begusic2024sciadv} with
$\|\rho_\beta^{1/4}\Delta O_k\rho_\beta^{1/4}\|_F^2$,
where $\rho_\beta\propto e^{-\beta H}$ is the Gibbs state at the initial energy.

\begin{figure}[!htbp]
\centering
\includegraphics[width=\linewidth]{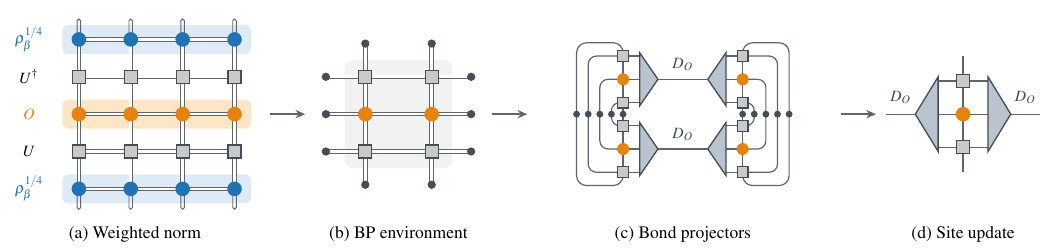}
\caption{One step of thermal-weighted PEPO compression, illustrated in one dimension.
(a) Pairing each of the five layers of $\rho_\beta^{1/4}U^\dagger O U\rho_\beta^{1/4}$
with its complex conjugate doubles the virtual bonds in the squared norm.
(b) At the BP fixed point, ten messages (dark dots) represent the environment
of the two sites adjacent to the bond being compressed. The messages above
and below the sites absorb the two thermal layers.
(c) Separating the bra and ket reveals how the messages connect the two copies
of $U^\dagger O U$. The resulting environment determines the bond projectors (triangles).
(d) Absorbing the projectors into the site tensor combines the three virtual
legs on each side into a single bond of dimension $D_O$.}
\label{fig:thermal-bp}
\end{figure}

The two thermal factors and the three layers of $U^\dagger O U$ give
five doubled layers in the norm network [Fig.~\ref{fig:thermal-bp}(a)].
We iterate one BP message per layer on each bond to a fixed point
[Fig.~\ref{fig:thermal-bp}(b)]. The messages determine the bond
projectors as in L2BP [Fig.~\ref{fig:thermal-bp}(c,d)]. The projectors
act only on the three operator layers, so at fixed thermal bond
dimension the cost per site remains $O(D_O^5)$ on the square lattice.

\begin{figure}[!htbp]
\centering
\includegraphics[width=\linewidth]{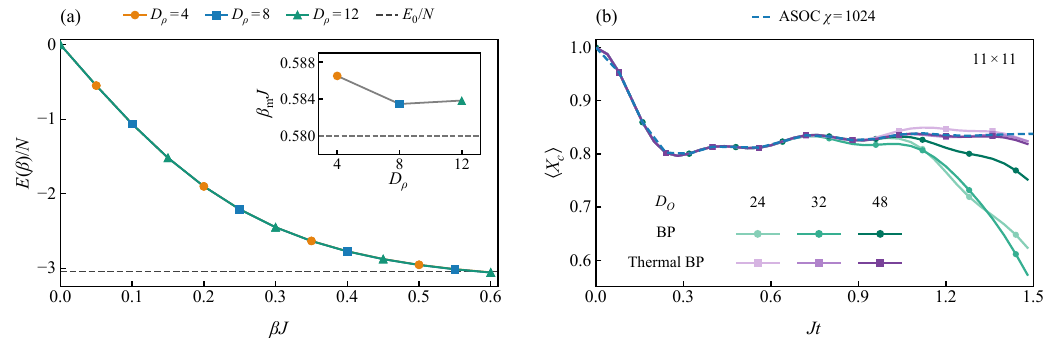}
\caption{Temperature matching and thermal-weighted PEPO dynamics on the $11\times11$ lattice.
(a) Thermal energy per site at $J\delta\tau=0.05$ for $D_\rho=4$, $8$,
and $12$. The inset shows
the inverse temperature $\beta_{\rm m}$ at which $E(\beta_{\rm m})=E_0$.
The dashed line in the inset marks $\beta J=0.58$.
(b) Central magnetization from ASOC and PEPO evolution with ordinary
and thermal BP at $D_O=24$, $32$, and $48$.}
\label{fig:thermal-checks}
\end{figure}

Matching the energy per site $-h$ of the fully $+x$-polarized state
gives $\beta J\simeq0.58$ for maximum bond dimensions $D_\rho=4$, $8$,
and $12$, using imaginary-time step $J\delta\tau=0.05$ [Fig.~\ref{fig:thermal-checks}(a)]. The thermal weight
$\rho_\beta^{1/4}$ at $\beta J=0.58$ is constructed by imaginary-time
evolution with maximum bond dimension $D_\rho=8$, step size $J\delta\tau=0.005$,
and truncation threshold $10^{-12}$. During real-time evolution, the
PEPO is truncated at a relative discarded squared weight of $10^{-10}$.

The evolved PEPO is contracted with the initial product state using
SRC--RTM~\cite{ouyang2026hubbard,camano2026src} at boundary bond dimension
$\chi=192$. The maximum change in $\langle X_c\rangle$ from
$\chi=128$ to $192$ is about $3\times10^{-4}$ in Fig.~\ref{fig:tfim}
and $3\times10^{-5}$ in Fig.~\ref{fig:thermal-checks}(b).

\subsection{Combining PEPS and PEPO evolution}
\label{sm:hybrid}
For Fig.~\ref{fig:tfim}, we evolve the PEPS~\cite{verstraete2004peps,lubasch2014}
by simple update~\cite{jiang2008simple} in the
Vidal gauge with $D=32,48$ and relative cutoff $10^{-12}$.
Measuring $X_c$ requires a double-layer contraction of the bra and ket.

\begin{figure}[!htbp]
\centering
\includegraphics[width=0.57\linewidth]{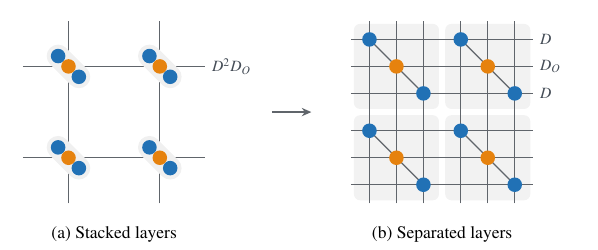}
\caption{Two representations of the PEPS+PEPO contraction.
(a) The virtual bonds of the bra, observable, and ket are fused into
a single bond of dimension $D^2D_O$.
(b) Arranging the three tensors diagonally within a $3\times3$ block
keeps their virtual bonds separate, with dimensions $D$, $D_O$, and $D$,
respectively.}
\label{fig:split-layout}
\end{figure}

For the PEPS+PEPO curve, we evolve the $D=48$ PEPS
forward to $Jt=1.68$ and the $D_O=32$ PEPO backward over the
remaining time.
To reduce the cost, we keep the PEPO exact only within $R$ lattice steps (Manhattan distance) of the measured site and replace it by the identity outside. $R$ is chosen so that the sum of the discarded singular-value weights on the truncated bonds is at most $10^{-5}$ ($R=2$ at early times and $R=8$ at late times). Inserting the PEPO between the bra and ket increases
the fused bond dimension from $D^2$ to $D^2D_O$
[Fig.~\ref{fig:split-layout}(a)].

To avoid forming these bonds, we extend the nested tensor network
construction~\cite{xie2017nested} to three layers. At each site we
place the bra, operator and ket along the diagonal of a $3\times3$
block [Fig.~\ref{fig:split-layout}(b)]. Identity tensors route the virtual bonds of the three layers
along separate rows and columns. We contract the enlarged network column
by column using SRC--RTM~\cite{ouyang2026hubbard,camano2026src}.
For $\langle\psi|\psi\rangle$, we use the same procedure with $2\times2$ blocks.
We increase the boundary bond dimension $\chi$ for both contractions
together, up to $\chi=640$. The final increase in $\chi$ changes their
ratio $\langle X_c\rangle$ by less than $10^{-3}$.

\section{Google XY magnon protocol}
\label{sm:xy}
\subsection{Magnon protocol and observable}
\begin{figure}[!htbp]
\centering
\includegraphics[width=\textwidth]{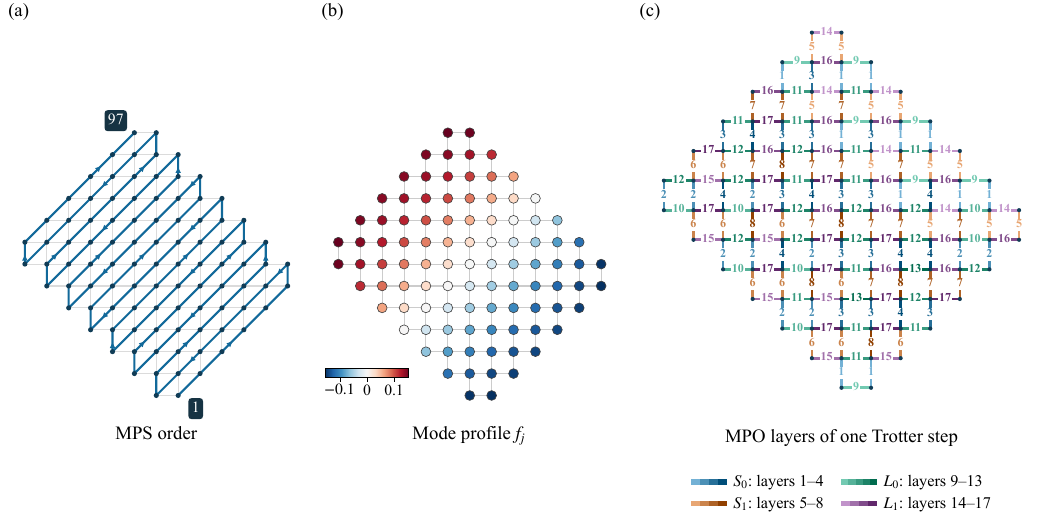}
\caption{The 97-qubit $XY$ lattice.
(a) Snake MPS site order along diagonals of constant $y-x$ for TEBD and ASOC.
(b) Normalized profile $f_j$ of the lowest magnon mode.
(c) MPO layers of one Trotter step. Colors mark the bond groups:
vertical bonds whose lower site has even ($S_0$) or odd ($S_1$) $y$,
and horizontal bonds whose left site has even ($L_0$) or odd ($L_1$)
$x$. The number on each bond gives the position of its layer in the
step, and within each group darker shades mark later layers. A step applies layers 1--17 and then repeats layers 9--13,
5--8, and 1--4. Layers 14--17 act for $\Delta t$, all others for
$\Delta t/2$.}
\label{fig:xy97-setup}
\end{figure}

Figure~\ref{fig:magnon} follows the uniform-coupling protocol
of Ref.~\cite{andersen2026magnon}.
That experiment probes individual magnon modes of a
97-qubit $XY$ magnet on Google's Willow processor through their
linear response to weak $Z$ rotations. As in the classical
complexity analysis of Ref.~\cite{andersen2026magnon}, we simulate
the nearest-neighbor $XY$ model with uniform couplings,
$H=(J/2)\sum_{\langle ij\rangle}(X_iX_j+Y_iY_j)$.
The 97 sites are integer points with
$6\le x+y\le18$ and $|y-x|\le7$
[Fig.~\ref{fig:xy97-setup}(a)].

The magnon modes are the normal modes of linear
spin-wave theory on the finite lattice~\cite{andersen2026magnon}.
Let $A$ be the adjacency matrix of the lattice and $D$ the diagonal
matrix whose entry $D_{jj}$ is the number of neighbors of site $j$.
With $v$ the normalized eigenvector of $D^{1/2}(D-A)D^{1/2}$ with the
lowest nonzero eigenvalue $\omega_1^2$, the profile of the lowest
magnon mode is
\begin{equation}
 f_j=\frac{\sqrt{D_{jj}}\,v_j}{\sqrt{\sum_k D_{kk}v_k^2}} ,
\end{equation}
normalized to $\sum_j f_j^2=1$ and
shown in Fig.~\ref{fig:xy97-setup}(b).

{We start from the N\'eel state $|\text{N\'eel}\rangle$ with
$|1\rangle$ on the even sublattice, $x+y$ even. The global gate
protocol (GGP) of Ref.~\cite{andersen2026magnon} evolves it with $H$ for
$Jt_{\rm GGP}=\pi/10$ and then applies a staggered $Z$ rotation,
\begin{equation}
 |\psi_0\rangle=\exp\Big[-i\frac{\pi}{8}\sum_j(-1)^{x_j+y_j}Z_j\Big]\,
 e^{-iHt_{\rm GGP}}\,|\text{N\'eel}\rangle,
\end{equation}
which prepares a low-energy state.

(The experiment has an option to evolve this state under $H$ for about $6.3/J$ to thermalize it before the kicks.
We omit this step, because Ref.~\cite{andersen2026magnon} found that it has only a small quantitative effect on the magnon frequencies and decay rates, and its experimental error analysis and classical complexity analysis is based on the protocol without thermalization.)
We then apply two kicks
\begin{equation}
 K_\pm=\exp\Big[\pm\frac{i\kappa}{2}\sum_j f_jZ_j\Big],\qquad
 \kappa=\frac{2}{\pi}\sqrt{\frac{\sum_k D_{kk}v_k^2}{\omega_1}}\simeq1.54,
\end{equation}
rotate each spin by a small angle about $z$, and both kicked states
$K_\pm|\psi_0\rangle$ then evolve under $H$ for a time $t$.
The observable is the magnon response function of the lowest mode,
obtained by weighting the difference of the local magnetizations of
the two states with the mode profile,}
\begin{equation}
 G(t)=\sum_j f_j
 \left(\langle Z_j(t)\rangle_+-\langle Z_j(t)\rangle_-\right).
\end{equation}

\subsection{TEBD and ASOC setup}
\label{sm:xy-asoc}
We use the second-order Trotter step
\begin{equation}
 U(\Delta t)=S_0\!\left(\frac{\Delta t}{2}\right)
 S_1\!\left(\frac{\Delta t}{2}\right)
 L_0\!\left(\frac{\Delta t}{2}\right)L_1(\Delta t)
 L_0\!\left(\frac{\Delta t}{2}\right)
 S_1\!\left(\frac{\Delta t}{2}\right)
 S_0\!\left(\frac{\Delta t}{2}\right),
 \label{eq:xy-trotter}
\end{equation}
where
\begin{equation}
\begin{aligned}
 S_0(\tau)&=\prod_{j:\,y_j\ \mathrm{even}}
 \exp\!\left[-\frac{iJ\tau}{2}\left(X_jX_{j+\hat y}+Y_jY_{j+\hat y}\right)\right],\\
 S_1(\tau)&=\prod_{j:\,y_j\ \mathrm{odd}}
 \exp\!\left[-\frac{iJ\tau}{2}\left(X_jX_{j+\hat y}+Y_jY_{j+\hat y}\right)\right],\\
 L_0(\tau)&=\prod_{j:\,x_j\ \mathrm{even}}
 \exp\!\left[-\frac{iJ\tau}{2}\left(X_jX_{j+\hat x}+Y_jY_{j+\hat x}\right)\right],\\
 L_1(\tau)&=\prod_{j:\,x_j\ \mathrm{odd}}
 \exp\!\left[-\frac{iJ\tau}{2}\left(X_jX_{j+\hat x}+Y_jY_{j+\hat x}\right)\right].
\end{aligned}
\end{equation}
Here $j+\hat y$ and $j+\hat x$ denote the upper and right neighbors of
site $j$, and the products run over the bonds of the lattice. The
gates within each factor act on disjoint pairs and commute
[Fig.~\ref{fig:xy97-setup}(c)]. The state preparation
$e^{-iHt_{\rm GGP}}$ uses five steps of $J\Delta t_{\rm GGP}=0.02\pi$.
After the kick, the evolution uses steps of $J\Delta t=0.04\pi$, and the simulated time after the kick is up to $Jt=18.10$, which is 144 steps.

The MPS used in both TEBD and ASOC follows a snake path along the diagonals of the lattice (constant $y-x$), reversing direction from one diagonal to the next [Fig.~\ref{fig:xy97-setup}(a)].
Every lattice bond joins two neighboring diagonals, so along this path a gate spans from 2 to 13 sites, and each gate acts as an MPO on the sites between its two qubits.

In ASOC, to represent the full Trotter step $U(\Delta t)$ as a tensor network operator, here we split each operator of $S_0, S_1, L_0, L_1$ into several groups.
This is to make sure that among each group at most one gate crosses any MPS bond, hence each group will form a single layer MPO.
This gives 4, 4, 5, and 4 groups (layers) for $S_0$, $S_1$, $L_0$, and $L_1$.
Eq.~\eqref{eq:xy-trotter} applies the groups in the order $S_0$, $S_1$, $L_0$, $L_1$, $L_0$, $S_1$, $S_0$, so one Trotter step consists of $4+4+5+4+5+4+4=30$ MPO layers, and the sequence of those MPO layers are marked in Fig.~\ref{fig:xy97-setup}(c).
After folding, each single layer $W_k$ has MPO bond dimension $D_W=16$.

TEBD evolves two states $K_\pm | \psi_0 \rangle$ separately while ASOC does not.
Starting from the state $\rho_{\rm GGP}=e^{-iHt_{\rm GGP}}|\text{N\'eel}\rangle\langle\text{N\'eel}|e^{iHt_{\rm GGP}}$, ASOC applies the difference of two channels $K_+R(\cdot)R^\dagger K_+^\dagger$ and $K_-R(\cdot)R^\dagger K_-^\dagger$ as a single-layer MPO,
\begin{equation}
 \rho_{\rm GGP}\;\mapsto\;
 K_+R\,\rho_{\rm GGP}\,R^\dagger K_+^\dagger
 -K_-R\,\rho_{\rm GGP}\,R^\dagger K_-^\dagger ,
\end{equation}
where $R=\exp[-i(\pi/8)\sum_j(-1)^{x_j+y_j}Z_j]$ is the staggered rotation.
Since $R$ and $K_\pm$ are products of single-qubit $Z$ rotations, each channel is a product of single-site operators on the folded state, and their difference is an MPO of bond dimension two.
Thus ASOC represents the difference of the two kicked states in the folded circuit and uses the mode operator $\sum_j f_j Z_j$ of bond dimension two on the opposite
boundary as the observable operator, so that one contraction gives $G(t)$ directly.
In total, the circuit consists of the preparation
(5 Trotter steps of 30 layers), the single layer that applies $R$ and the kicks $K_\pm$, and the evolution (30 layers per Trotter step).
At the longest time, $Jt=18.10$ or 144 steps, this gives $5\times30+1+144\times30=4471$ MPO layers.

We here use the computational basis $\{|0\rangle\langle0|,|0\rangle\langle1|,|1\rangle\langle0|,|1\rangle\langle1|\}$ for each physical index of the folded MPS, instead of the Pauli basis of Sec.~\ref{sm:projectors}.
Since the $XY$ evolution conserves $\sum_j Z_j$, this choice makes all MPS and MPO tensors block sparse under the corresponding $U(1)$ symmetry~\cite{singh2011u1}, and the blocks are compressed and contracted separately.

As in Sec.~\ref{sm:projectors}, to save the cost of walltime, we reach later times by
appending Trotter steps and resuming the sweeps from the state and
observable MPS of an earlier time.
At each sampled time, we read $G(t)$ at the final cut after a forward sweep.
Here at each time point we conducted at least four half-sweeps, and made sure that the last two forward readings differ by no more than $10^{-3}$.
At the longest simulated time ($Jt=18.10$), a forward or backward RTM sweep on a single NVIDIA H200 took about 2.6 hours at $\chi=2048$, 4.0 hours at $\chi=2896$, and 11 hours at $\chi=4096$.

\subsection{Frequency and decay rate}
\label{sm:xy-freq}
Here we show how we evaluate the frequency and decay rate of the lowest magnon mode in the 97-qubit uniform $XY$ model given the converged ASOC results as shown in Fig.~\ref{fig:magnon}.
Following Ref.~\cite{andersen2026magnon}, we define the frequency and decay rate of the magnon mode from the sine transform of $G(t)$,
\begin{equation}
 \tilde G(\nu)=\int_0^{t_{\max}} G(t)\sin(\nu t)\,dt,
\end{equation}
\begin{equation}
 \omega=\frac{\int_0^{\nu_{\max}} \nu\,\tilde G(\nu)^2\,d\nu}
             {\int_0^{\nu_{\max}} \tilde G(\nu)^2\,d\nu},\qquad
 \Gamma=\frac{1}{2\pi}
 \frac{\left[\int_0^{\nu_{\max}} \tilde G(\nu)\,d\nu\right]^2}
      {\int_0^{\nu_{\max}} \tilde G(\nu)^2\,d\nu},
 \label{eq:xy-freq}
\end{equation}
where $t_{\max}$ is the final simulated time and $\nu_{\max}=\pi/h\simeq6.25J$ is set by the sampling interval $Jh=0.16\pi$ of $G(t)$.
Here $\omega$ is the mean
frequency of the spectrum and $\Gamma$ measures its width.
We evaluate the time integral as a trapezoidal sum over the sampled values of $G(t)$.

The main text of Ref.~\cite{andersen2026magnon} also extracts $\omega$ and $\Gamma$ by fitting exponentially decaying sinusoids, $G(t)=Ae^{-\Gamma t}\sin(\omega t+\phi)$, to the measured signal, for its simplicity and robustness to shot noise.
However in our classical simulation the lowest magnon mode cannot be accurately described by a decaying sinusoid, and the fitted $\omega$ and $\Gamma$ will contain extra errors.
We therefore use Eq.~\eqref{eq:xy-freq}, following the protocol of Ref.~\cite{andersen2026magnon} for its experimental error analysis and classical resource estimates.

Based on this definition Eq.~\eqref{eq:xy-freq}, Ref.~\cite{andersen2026magnon} also reports median relative errors of $0.7\%$ and $7.8\%$ for $\omega$ and $\Gamma$ from experiments on up to 31 qubits.
We estimate the uncertainty of the ASOC results from the data in Figs.~\ref{fig:magnon}(b) and \ref{fig:magnon}(c) by comparing the combinations of $(t_{\max},\chi)$ with $\chi=2048, 2896$ and $Jt_{\max}=14$--$18$.
In this region, $\omega$ and $\Gamma$ only change by about $0.3\%$ and $2\%$.
Hence, we give the estimate that $\omega=0.536(2)J$ and $\Gamma=0.159(3)J$, whose uncertainties are below the experimental errors of $0.7\%$ and $7.8\%$.

\subsection{PEPS and PEPO evolution}
\label{sm:xy-peps}
\begin{figure}[!htbp]
\centering
\includegraphics[width=.8\linewidth]{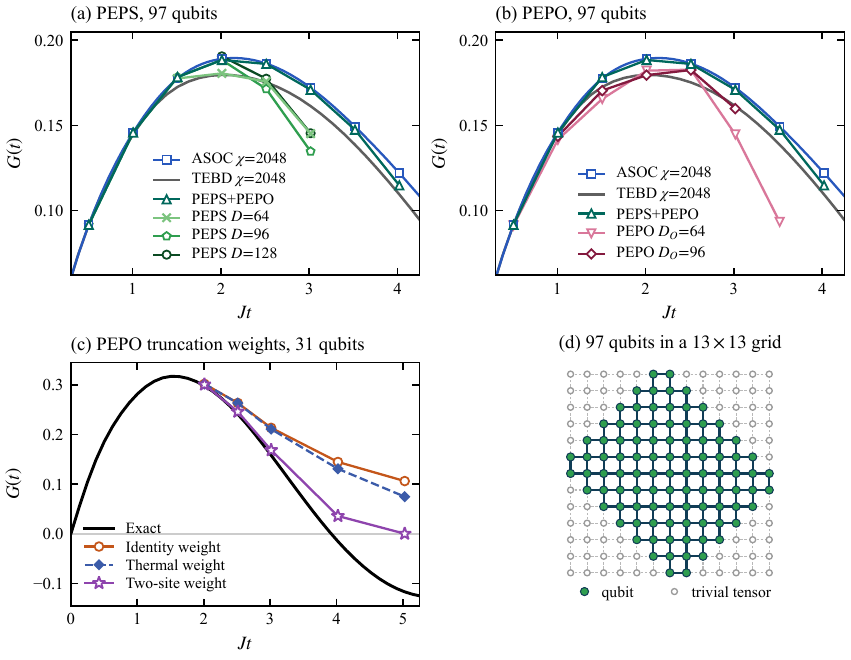}
\caption{PEPS and PEPO evolution of the lowest magnon mode.
First peak of $G(t)$ on 97 qubits from (a) PEPS and (b) PEPO with different
bond dimensions, compared with ASOC, TEBD, and PEPS+PEPO
(PEPS with $D=96$ to $Jt=2.01$, then PEPO with $D_O=64$).
(c) PEPS+PEPO evolution on 31 qubits with different weights in the PEPO
truncation, compared with the exact result. The PEPS with $D=16$ is evolved
to $Jt=1.01$ and the PEPO with $D_O=16$ over the remaining steps. The thermal
weight uses $\beta J=0.98$.
(d) The 97 qubits embedded in a $13\times13$ grid. Dashed lines are bonds
of dimension one.}
\label{fig:xy-peps}
\end{figure}

We also run PEPS, PEPO and PEPS+PEPO on the 97-qubit lattice, with bond dimensions as large as we could afford, and compare them with ASOC in Figs.~\ref{fig:xy-peps}(a) and \ref{fig:xy-peps}(b).
We follow the same setup of the $11\times11$ Ising model in Secs.~\ref{sm:thermal} and~\ref{sm:hybrid}, with the expectation values contracted in the block layouts of Fig.~\ref{fig:split-layout} by SRC--RTM.
Here we use the same Trotter circuit of Sec.~\ref{sm:xy-asoc} and $U(1)$-symmetric tensors.

We evolve one PEPS for each of the two kicks, and the PEPO starts from the mode operator $\sum_j f_jZ_j$.
With bond dimensions up to $D=128$ and $D_O=96$, PEPS and PEPO alone both fall below ASOC around the first peak.
Combining them, with a $D=96$ PEPS evolved to $Jt\simeq2$ and a $D_O=64$ PEPO for the remaining time, follows ASOC much longer and starts to deviate only at $Jt\simeq4$.
To converge the boundary MPS contraction of PEPS, PEPO and PEPS+PEPO, the change of $G(t)$ between the two largest $\chi$ is kept at about $0.005$ or less (it is $0.0064$ for PEPS at $D=128$ and $Jt\simeq3$), and the boundary MPS bond dimension $\chi$ here can be as large as $1536$ for PEPS+PEPO at $Jt\simeq4$.

The main difference from the Ising calculation is the PEPO truncation.
Different from the thermal weight and identity weight in Sec.~\ref{sm:thermal}, we use a weight that keeps the correlations between the two sites of each gate.
After applying a gate on sites $i$ and $j$, we truncate their shared bond to $D_O$ by minimizing
\begin{equation}
 \bigl\|\rho_{ij}^{1/4}\,\Delta O\,\rho_{ij}^{1/4}\bigr\|_F,
 \label{eq:two-site-update}
\end{equation}
where $\Delta O$ is the change of the PEPO due to this truncation, and $\rho_{ij}$ is the two-site reduced density matrix of the evolved state.
The environment is approximated by the simple-update bond weights of the PEPO.
We initialize the two new tensors by the simple-update truncation and optimize them by alternating least squares.
We compute $\rho_{ij}$ once, from a $D=32$ PEPS at $Jt=1.01$ averaged over the two kicks, and use it for all gates on the bond $(i,j)$.

On 31 qubits, where exact results are available, this update follows the exact dynamics for longer than the identity and thermal weights at the same bond dimensions $D=D_O=16$, although it also becomes inaccurate at late times [Fig.~\ref{fig:xy-peps}(c)].
We therefore use it for all PEPO evolutions on 97 qubits.

The geometry of boundary MPS contraction is also different from the Ising calculation.
The 97 sites are a diamond [Fig.~\ref{fig:xy97-setup}(a)] and we embed it in a $13\times13$ square grid [Fig.~\ref{fig:xy-peps}(d)] and place trivial tensors with bond dimension one on the empty sites, so that the same column-by-column contraction applies.

\section{Quantinuum H2 experiment}
\label{sm:quantinuum}
\subsection{ASOC setup}
\label{sm:digital}
For the $7\times8$ torus in Fig.~\ref{fig:quantinuum}, we use the same
symmetric second-order Trotter step as in the Quantinuum
experiment~\cite{haghshenas2026},
\[
 U(\Delta t)=
 \left(\prod_i e^{-iJ\Delta t X_i}\right)
 \left(\prod_{\langle ij\rangle} e^{iJ\Delta t Z_i Z_j}\right)
 \left(\prod_i e^{-iJ\Delta t X_i}\right),
 \qquad J\Delta t=0.25.
\]
Each spin starts in $\cos(\theta/2)|0\rangle+\sin(\theta/2)|1\rangle$
with $\theta=\pi/18$. This corresponds to the experimental tilt
$\Delta\theta=2\pi/9$ relative to the mean-field ground state at
$\theta_{\min}=-\pi/6$. The observable $\Ztot^2$ has an exact MPO
representation of bond dimension three.

\begin{figure}[!htbp]
\centering
\begingroup
\setlength{\unitlength}{.006\linewidth}
\begin{picture}(100,45.45)
  \put(0,0){\includegraphics[width=.60\linewidth]{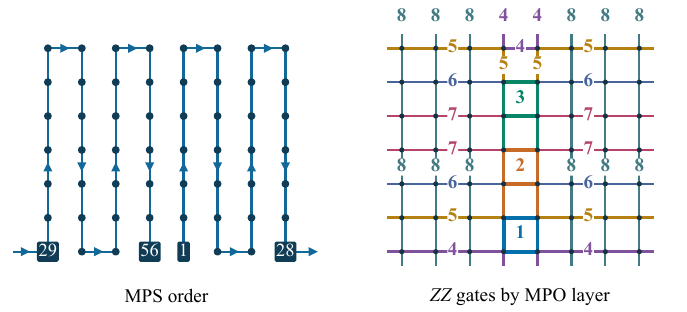}}
  \put(2,42){\makebox(0,0)[l]{\small (a)}}
  \put(52,42){\makebox(0,0)[l]{\small (b)}}
\end{picture}
\endgroup
\caption{MPS ordering and $ZZ$ gate grouping on the $7\times8$ torus.
(a) The arrows trace the MPS from site 1 to site 56. The path crosses
the periodic boundary from site 28 on the right edge to site 29 on the left.
(b) Each bond represents a $ZZ$ gate. Colors and numbers identify the
eight MPO layers. The two segments extending beyond opposite edges in the
same row or column represent a single bond across the periodic boundary.}
\label{fig:snake-torus}
\end{figure}

The MPS follows a snake path through eight columns of seven sites
[Fig.~\ref{fig:snake-torus}(a)]. As in Sec.~\ref{sm:critical}, we group
the $ZZ$ gates so that at most two cross any MPS bond in each layer.
On the torus this gives eight MPO layers per Trotter step [Fig.~\ref{fig:snake-torus}(b)].
The first and last layers absorb the field half-steps. After folding,
each layer $W_k$ has MPO bond dimension $D_W\leq16$.

After each circuit extension, we perform 4 to 10 half-sweeps at the
target bond dimension. We stop when the mean of
$\bbra{O_k}\rho_k\rangle\!\rangle$ over all $K+1$ cuts changes by less
than $10^{-3}$ between successive forward sweeps.
At $Jt=6$ (24 steps), a single forward or backward RTM sweep took
about 4.4 minutes at $\chi=1024$ on one NVIDIA GH200 and 27 minutes at
$\chi=2048$ on one NVIDIA H200. At $\chi=4096$, a sweep took about
5.6 hours on one H200, including data transfers between host and GPU memory.

\subsection{Bond-dimension extrapolation of ASOC}
\label{sm:fits}
\begin{figure}[!htbp]
\centering
\includegraphics[width=.92\linewidth]{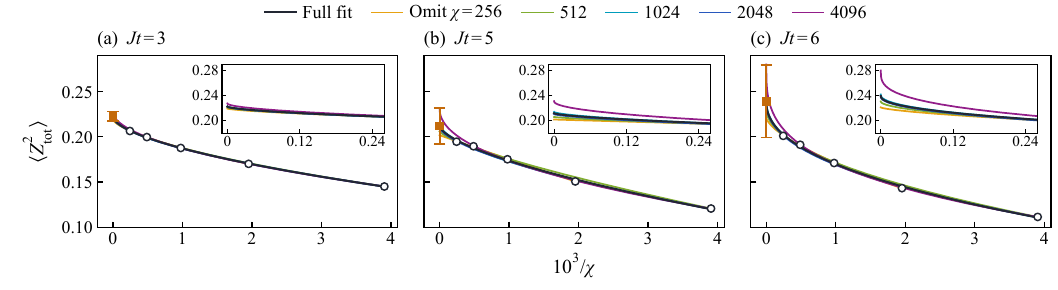}
\caption{ASOC extrapolations on the $7\times8$ torus at (a) $Jt=3$, (b) $Jt=5$, and (c) $Jt=6$. Black curves fit all
five points (open circles). The legend identifies the omitted $\chi$
for each refit. The insets show the fits near $1/\chi=0$.
Orange squares with error bars show $m_\infty\pm\sigma_{\rm JK}$.}
\label{fig:bond-fits}
\end{figure}

At each time step, we fit $\langle\Ztot^2\rangle_\chi=m_\infty+a(\chi/256)^{-p}$
with $p>0$ to the five ASOC values at $\chi=256,512,1024,2048,4096$
by unweighted least squares. The intercept $m_\infty$ at $1/\chi=0$
gives the extrapolation in Fig.~\ref{fig:quantinuum}.
Let $m_i$ denote the extrapolated value obtained by omitting the
$i$th bond dimension [colored curves in Fig.~\ref{fig:bond-fits}].
The jackknife standard error is given by
$\sigma_{\rm JK}^2=\frac45\sum_{i=1}^5(m_i-\bar m)^2$,
where $\bar m$ is the mean of the five extrapolated values.

\subsection{PEPS evolution with belief propagation}
\label{sm:peps-digital}
We evolve a PEPS on the $7\times8$ torus using norm-based belief
propagation (BP) with maximum bond dimensions $D=32$ and $48$.
Both calculations give identical results through $Jt=1.25$, since
the PEPS bond dimension never exceeds 32 over this interval. We therefore
show the $D=48$ results separately in Fig.~\ref{fig:quantinuum} only for $Jt\geq1.5$.

Following Ref.~\cite{haghshenas2026}, we sample $Z$-basis configurations
$\boldsymbol s$ from an independently evolved MPS and reweight them
to estimate the squared magnetization in Fig.~\ref{fig:quantinuum}.
For proposal probabilities $q(\boldsymbol s)$ and $N$ samples with spins $s_{ai}=\pm1$,
\begin{equation}
 \label{eq:torus-is}
 \langle\Ztot^2\rangle \simeq
 \sum_{a=1}^{N}\hat w_a\left(\frac{1}{56}\sum_i s_{ai}\right)^2,
 \qquad
 \hat w_a=\frac{w_a}{\sum_b w_b},\qquad
 w_a=\frac{|\langle\boldsymbol s_a|\psi_D\rangle|^2}{q(\boldsymbol s_a)} .
\end{equation}

\begin{figure}[!htbp]
\centering
\includegraphics[width=.93\linewidth]{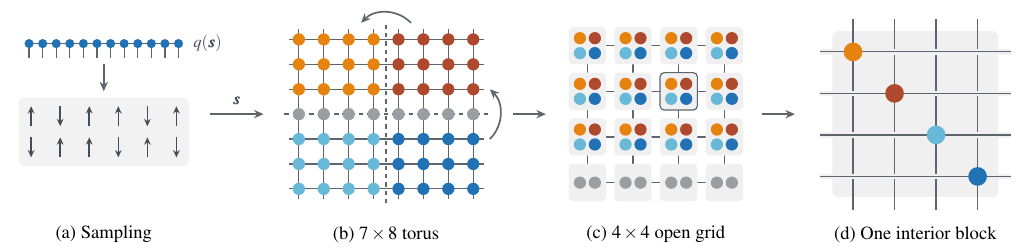}
\caption{Folding a periodic PEPS to evaluate $\langle\boldsymbol s|\psi_D\rangle$.
(a) The sampled spins $\boldsymbol s$ (shown schematically) fix the physical indices.
(b) Dashed lines mark the folds. (c) Each block contains one tensor from
each colored quadrant or two from the gray row. (d) The four tensors in a folded
block are arranged along the diagonal.}
\label{fig:torus-sampling}
\end{figure}

We draw 500 samples per time point from a bond-2048 MPS and average
the MPS probabilities over all 56 translations to obtain $q$.
To evaluate each PEPS amplitude, we fix the physical indices to the
sampled spins and fold the torus along both axes into an open
$4\times4$ array of blocks [Fig.~\ref{fig:torus-sampling}].
Staggering the tensors within each block lets us route the bonds
separately with identities, avoiding a fused bond of dimension $D^4$.
We contract the network with SRC--RTM~\cite{ouyang2026hubbard,camano2026src}
at boundary bond dimension $4D$.

\begin{figure}[!htbp]
\centering
\includegraphics[width=.57\linewidth]{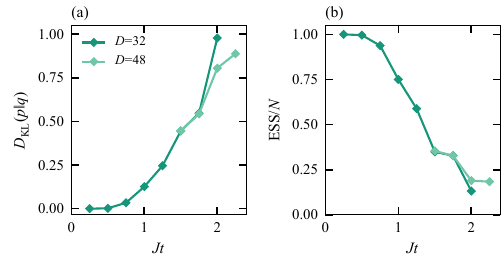}
\caption{Importance sampling on the torus. (a) Kullback--Leibler divergence
between the PEPS and MPS distributions. (b) Effective sample fraction.}
\label{fig:torus-is-kl}
\end{figure}

The Kullback--Leibler divergence $D_{\rm KL}(p\Vert q)$ measures how
closely the MPS proposal $q$ matches the PEPS distribution
$p(\boldsymbol s)\propto|\langle\boldsymbol s|\psi_D\rangle|^2$.
Using the normalized importance weights $\hat w_a$ in Eq.~\eqref{eq:torus-is},
we estimate
$D_{\rm KL}(p\Vert q)=\sum_{\boldsymbol s}p(\boldsymbol s)
\ln[p(\boldsymbol s)/q(\boldsymbol s)]\simeq\sum_a\hat w_a\ln(N\hat w_a)$.
From $Jt=1$ to $2$, the estimated divergence rises from 0.13 to 0.98
for $D=32$ and to 0.80 for $D=48$ [Fig.~\ref{fig:torus-is-kl}(a)].
For both bond dimensions, the importance weights become more uneven
and the effective sample size $\mathrm{ESS}=1/\sum_a\hat w_a^2$
decreases [Fig.~\ref{fig:torus-is-kl}(b)].

We estimate the sampling uncertainty by bootstrap resampling.
We draw $N$ configuration--weight pairs uniformly with replacement
and reevaluate Eq.~\eqref{eq:torus-is}. The PEPS error bars in
Fig.~\ref{fig:quantinuum} give the standard deviation over 4000 bootstrap
replicates.

We report PEPS results through $Jt=2$ for $D=32$ and $Jt=2.25$ for
$D=48$. At the next step in each case, the PEPS evolved with BP
compression develops a spurious, nearly polarized component.

\subsection{PEPS+PEPO on the torus}
\label{sm:abo}
As an independent check of the sampled PEPS results, we also estimate $\langle\Ztot^2\rangle$ by combining PEPS and PEPO evolution as in Sec.~\ref{sm:hybrid}, with a direct tensor-network contraction in place of sampling.
Since the circuit and the initial state are translation invariant,
\begin{equation}
 \langle\Ztot^2\rangle=\frac{1}{56}\sum_{\boldsymbol r}\langle Z_0Z_{\boldsymbol r}\rangle ,
\end{equation}
and displacements related by reflections give the same correlator, which leaves 19 distinct correlators besides the on-site term $Z_0^2=I$.
For each of them, we evolve a translation-invariant $D=48$ PEPS to one step before the target time and $Z_0Z_{\boldsymbol r}$ backward through the final step as a PEPO without truncation.

\begin{figure}[!htbp]
\centering
\begingroup
\setlength{\unitlength}{.01\linewidth}
\begin{picture}(100,22.58)
  \put(7.5,0){\includegraphics[width=.85\linewidth]{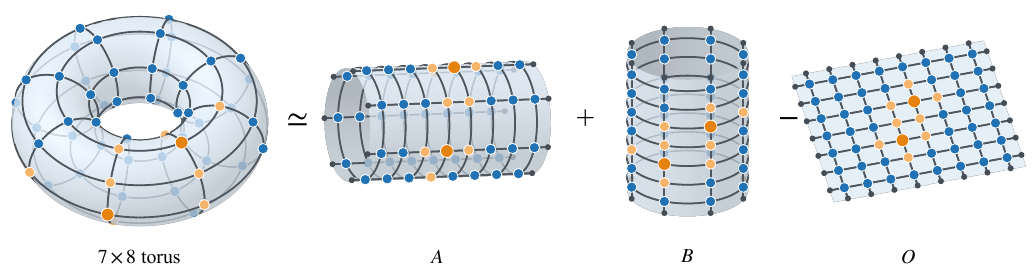}}
  \put(4.5,21){\makebox(0,0)[l]{\small (a)}}
\end{picture}\\[4pt]
\begin{picture}(100,45.65)
  \put(20,0){\includegraphics[width=.6\linewidth]{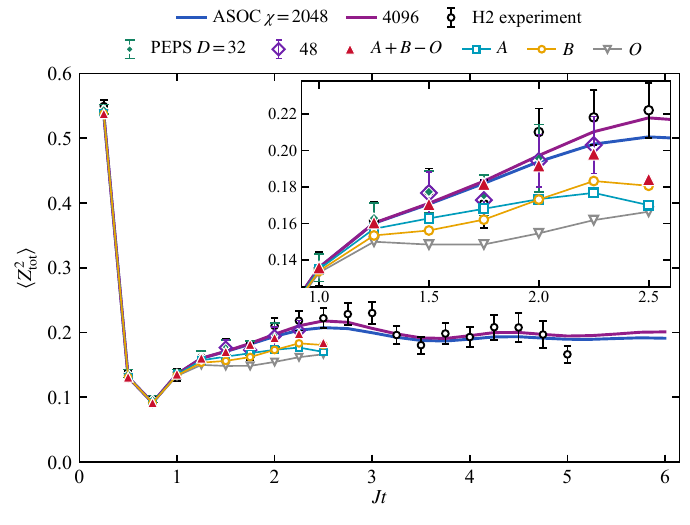}}
  \put(19.5,39.3){\makebox(0,0)[l]{\small (b)}}
\end{picture}
\endgroup
\caption{PEPS+PEPO contraction on the $7\times8$ torus.
(a) The torus, the two cylinders $A$ and $B$, and the open network $O$.
Dark dots mark BP messages on the cut bonds and orange sites mark the support of the observable.
(b) Squared magnetization from $A+B-O$ compared with ASOC at $\chi=2048$ and $4096$, sampled PEPS
and the H2 experiment~\cite{haghshenas2026}.
The cylinders $A$ and $B$ and the open network $O$ are also shown separately.
The inset shows $1\le Jt\le2.5$.}
\label{fig:abo}
\end{figure}

The resulting network is periodic in both directions, which makes a direct contraction expensive.
We therefore cut the torus in both directions away from the operators and close the exposed bonds with BP messages, which gives the open network $O$ [Fig.~\ref{fig:abo}(a)].
Reconnecting the bonds in only one direction gives the cylinder $A$ (seven-site circumference) or $B$ (eight-site circumference).
We add the two corrections to $O$ as a first-order approximation, which neglects the joint effect of reconnecting both directions,
\begin{equation}
 \langle Z_0Z_{\boldsymbol r}\rangle\simeq O+(A-O)+(B-O)=A+B-O .
 \label{eq:abo}
\end{equation}

The open network $O$ is contracted using the same SRC--RTM protocol as in Sec.~\ref{sm:hybrid}.
The cylinders $A$ and $B$ are contracted with a periodic boundary MPS, which absorbs the ket, operator and bra layers of one ring at a time, starting from the BP messages at one open end.
After each layer, every bond is truncated back to $\chi$ with local oblique projectors~\cite{wang2011cluster,corboz2014competing}, constructed from the neighboring boundary tensors.
We use a boundary bond dimension of at most $\chi=4D=192$ for $A$, $B$ and $O$, and normalize each correlator by the contraction of the same network without the operators.
For $Jt\leq 2.25$, $A+B-O$ agrees with the sampled PEPS results to within about one standard error [Fig.~\ref{fig:abo}(b)], which supports the sampling procedure.

\clearpage
\end{document}